\documentclass[twocolumn,showpacs,preprintnumbers,amsmath,amssymb,prl]{revtex4-2}

\usepackage{graphicx}
\usepackage{amsmath}
\usepackage{amssymb}
\usepackage{physics}
\usepackage{hyperref}
\usepackage{xcolor}
\usepackage{booktabs}
\usepackage{microtype}

\begin{document}

\preprint{}

\title{A Proposed Surface-Code Search for Spin-Sector Collapse Noise on an
  Ion-Trap Quantum Computer}

\author{Alexander Buts}
\affiliation{Global Technology Applied Research,
  JPMorgan Chase \& Co., New York, NY 10001}

\date{\today}

\begin{abstract}
We propose a trapped-ion quantum error correction (QEC) experiment to
constrain additional spin-qubit noise that may arise in objective-collapse
models with a nonzero projection onto the encoded degrees of freedom.
Whether such noise survives QEC depends on its operator and correlations;
local correctable collapse channels do not necessarily produce a logical
error floor.  The proposed experiment would run $d=3$ and $d=5$ rotated
surface-code memories simultaneously on 66 physical qubits.  We describe a
conditional phenomenological model for distance-dependent logical errors.
An upturn across these two distances
would motivate tests at a third distance and independent noise
characterisation, but would not identify objective collapse by itself.
We establish that collapse and environmental channels with the same
generator are not separately identifiable, even with adaptive syndrome
measurements, and give a reproducible local-dephasing bound.  We derive an
idealised per-shot sensitivity formula and identify the background
measurements needed for a numerical bound.  Power-spectrum monitoring
is retained only as an outlook requiring a calibrated measurement model.
The $d=3,5,7$ comparison (163 physical qubits) is a target for future
hardware and controlled scaling studies.
\end{abstract}


\maketitle

\section{Introduction}

The measurement problem is among the oldest unsolved questions in quantum
mechanics.  Standard quantum theory provides no dynamical account of why
and when a superposition becomes a definite outcome.  Proposed resolutions
include Everettian no-collapse approaches, relational and
epistemic/operational interpretations, and
\emph{objective collapse theories} (OCTs), in which the wave function
undergoes a real, spontaneous reduction process that is part of the physical
dynamics.

The most developed OCTs are the Ghirardi--Rimini--Weber (GRW)
model~\cite{GRW1986} and its continuous extension, Continuous Spontaneous
Localisation (CSL)~\cite{Pearle1989,Ghirardi1990}, which add a nonlinear
stochastic term to the Schr\"odinger equation.  Amplification is
model- and geometry-dependent: original GRW amplification is linear in
particle number.  Mass-proportional CSL can give quadratic mass scaling
within a correlation volume for sufficiently separated branches, while
well-separated clusters contribute approximately additively.  The rate
depends on the branch displacement relative to the correlation length
$r_C$, not just the register's total mass~\cite{Bassi2013}.

A parallel line of work, initiated by Di\'osi~\cite{Diosi1987,Diosi1989}
and independently by Penrose~\cite{Penrose1996,Penrose2004}, proposes that
the agent of collapse is gravity.  In Penrose's \emph{objective reduction}
(OR) framework, a superposition of two mass distributions collapses at a
rate $\Gamma_\mathrm{DP}=E_G/\hbar$, where the gravitational self-energy is
\begin{equation}
  E_G = \frac{G}{2}\iint
        \frac{\Delta\rho(\mathbf{r})\,\Delta\rho(\mathbf{s})}
             {|\mathbf{r}-\mathbf{s}|}
        \,\mathrm{d}^3r\,\mathrm{d}^3s,
  \label{eq:DP}
\end{equation}
with $\Delta\rho=\rho-\rho'$ the mass-density difference between the two
branches.  Marshall \emph{et al.}~\cite{Marshall2003} proposed the first
table-top test using a micro-mirror in a Fabry--P\'erot cavity.  Subsequent
proposals include massive-particle superpositions~\cite{RomeroIsart2011}
and space-based mesoscopic-nanoparticle
experiments~\cite{Kaltenbaek2016,Gasbarri2021}.  The terrestrial
MAGIS-100 atom interferometer is a distinct 100-m-baseline instrument
at Fermilab~\cite{Abe2021}.

Non-interferometric tests using gravitational wave
detectors~\cite{Carlesso2016} and ultracold cantilevers~\cite{Vinante2017}
constrain model-dependent combinations of the collapse rate, correlation
length, and noise spectrum.
The underground radiation test of Donadi \emph{et al.}~\cite{Donadi2021}
instead constrains a regularized gravity-related Di\'osi--Penrose model;
it is not a CSL collapse-rate bound.  We make no common numerical
rate comparison between these different models.

These experiments constrain specific collapse models.  Their interpretation
depends on the tested operator, backgrounds, and alternative explanations;
they do not by themselves resolve the conceptual question:
\emph{is wave function reduction real?}

Here we examine a conditional test of collapse operators that couple to
the spin/hyperfine states of trapped ions.  Some such operators may have
a distinguishable logical signature after QEC, but local correctable
operators need not.  Conventional correlated or device-dependent noise
can produce similar distance dependence, so independent characterisation
is essential.  The proposed comparison requires a high-fidelity ion-trap
processor with mid-circuit measurement; its sensitivity depends on the
implemented circuits and measured noise.

\section{Theoretical Framework}

\subsection{General Objective Collapse Model}

Let $\ket{\psi_t}$ evolve under the Schr\"odinger equation plus an OCT
term.  A normalized Markovian stochastic evolution for Hermitian collapse
operators is~\cite{Bassi2013}:
\begin{multline}
  \mathrm{d}\ket{\psi}
  = \Bigl[-\tfrac{i}{\hbar}H\,\mathrm{d}t
    + \sum_k \Bigl(\sqrt{\gamma_k}
      \bigl(L_k - \langle L_k\rangle\bigr)\mathrm{d}W_k\\
    - \tfrac{\gamma_k}{2}
      \bigl(L_k - \langle L_k\rangle\bigr)^2\mathrm{d}t\Bigr)
    \Bigr]\ket{\psi},
  \label{eq:SSE}
\end{multline}
where $L_k$ are collapse operators, $\gamma_k$ are collapse rates, and
$W_k$ are independent Wiener processes.  Averaging over trajectories gives
the Lindblad master equation:
\begin{equation}
  \dot\rho
  = -\tfrac{i}{\hbar}[H,\rho]
  + \sum_k \gamma_k\!\left(L_k\rho L_k^\dagger
    - \tfrac{1}{2}\{L_k^\dagger L_k,\rho\}\right).
  \label{eq:Lindblad}
\end{equation}

A logical-noise measurement constrains only combinations of $\gamma_k$
and $L_k$ to which the encoded qubit is sensitive.  If $L_k$ is
dimensionful, $\gamma_k$ includes the corresponding inverse-square units;
it is a rate in $\mathrm{s}^{-1}$ for dimensionless $L_k$.

For example, one mass-proportional CSL convention is
\begin{align}
 g_{r_C}(\mathbf{x})
   &= (\pi r_C^2)^{-3/4}e^{-|\mathbf{x}|^2/(2r_C^2)},\\
 L(\mathbf{x})
   &=\sum_j\frac{m_j}{m_0}g_{r_C}(\mathbf{x}-\hat{\mathbf{q}}_j),\\
 \mathcal{L}_{\rm CSL}(\rho)
   &=-\frac{\lambda}{2}\int\!\mathrm{d}^3x\,
      [L(\mathbf{x}),[L(\mathbf{x}),\rho]].
\end{align}
Here $m_0$ is a reference nucleon mass, $\int g_{r_C}^2\mathrm{d}^3x=1$,
and $\lambda$ is the asymptotic decoherence rate for a single mass $m_0$
at separations much larger than $r_C$.  Original GRW instead uses
discrete localization jumps; it is not identified with this continuous
mass-density generator~\cite{GRW1986,Bassi2013}.

Penrose's branch-pair functional $E_G$ in Eq.~\eqref{eq:DP} is not a
state-independent operator and does not define $L=\hat E_G^{1/2}$.
A separate regularized Di\'osi-type model can be specified by
\begin{multline}
 \mathcal{L}_{\rm DP}(\rho)=-\frac{G}{2\hbar}
 \iint\frac{\mathrm{d}^3x\,\mathrm{d}^3y}{|\mathbf{x}-\mathbf{y}|}
 [\hat\mu_{r_0}(\mathbf{x}),
 [\hat\mu_{r_0}(\mathbf{y}),\rho]],\\
 \hat\mu_{r_0}(\mathbf{x})=\sum_j m_j
 \frac{e^{-|\mathbf{x}-\hat{\mathbf{q}}_j|^2/(2r_0^2)}}
 {(2\pi r_0^2)^{3/2}},\qquad r_0>0.
 \label{eq:DP_generator}
\end{multline}
For approximate mass-density eigenbranches this convention gives
decoherence at $E_G/\hbar$, with the densities in Eq.~\eqref{eq:DP}
smeared at $r_0$.  Its predictions depend on that regularization;
Penrose's heuristic alone fixes neither this generator nor $r_0$
~\cite{Diosi1987,Diosi1989,Bassi2013}.

\subsection{Specified Spin-Dephasing Benchmark}

As a concrete phenomenological spin-sector collapse hypothesis, take
independent computational-basis operators $L_j=Z_j$ on the $n=d^2$ data
qubits, with a per-qubit rate $\gamma_0$.  Here $Z_j$ is defined in the
encoded barium basis, not the coolant's hyperfine basis.  The subsection
``Model Dependence and the Spin-Sector Caveat'' specifies an explicit
atomic-space extension and its conditional stability properties.  On the
register,
\begin{equation}
  \mathcal{L}_{\mathrm{loc}}(\rho)
  =\gamma_0\sum_{j=1}^{d^2}(Z_j\rho Z_j-\rho).
  \label{eq:local_collapse}
\end{equation}
This Markovian model is operationally identical to ordinary independent
$Z$ dephasing.  Over an ideal cycle of duration $\tau$, each data qubit
has a $Z$-fault probability
$p_Z=(1-e^{-2\gamma_0\tau})/2$.  An ideal distance-$d$ decoder
corrects every pattern of at most $t=\lfloor(d-1)/2\rfloor$ faults,
so for independent errors its logical failure probability obeys
\begin{equation}
  \begin{split}
  p_{L,\mathrm{loc}}(d)
  &\leq\sum_{k=t+1}^{d^2}\binom{d^2}{k}
       p_Z^k(1-p_Z)^{d^2-k}\\
  &=O\!\left((\gamma_0\tau)^{t+1}\right).
  \end{split}
  \label{eq:local_bound}
\end{equation}
Thus this specified collapse operator does \emph{not} give an
unsuppressible term linear in $\gamma_0$ after ideal QEC.  An
uncorrectable correlated operator would require its own physical
motivation and circuit-level derivation; these data alone cannot
distinguish the origin of local dephasing.
In particular, if ordinary noise has the same generator with rate
$\gamma_\mathrm{env}$, all syndrome and logical statistics depend only
on $\gamma_\mathrm{tot}=\gamma_0+\gamma_\mathrm{env}$.  The two rates
are not separately identifiable from this experiment.  With a
calibrated upper confidence limit on $\gamma_\mathrm{tot}$ and
nonnegative rates, one can bound $\gamma_0$ conditionally, but not
attribute a nonzero fitted rate to objective collapse.

\subsection{Identifiability Under Syndrome Measurements}

More generally, suppose that between control operations the register
obeys
\begin{equation}
 \dot\rho=\left[\mathcal{L}_{\rm known}(t)
 +(\gamma_0+\gamma_{\rm env})\mathcal{D}\right](\rho),
 \label{eq:identifiability}
\end{equation}
where $\mathcal{D}$ is a fixed generator shared by the two putative
sources.  Assume that preparation, control, and measurement instruments
do not depend separately on the two unknown rates.  Then every joint
distribution of syndrome records and final logical outcomes depends on
the rates only through their sum.  To see this, each inter-measurement
propagator depends only on that sum.  Composing it with the instrument
for each recorded outcome preserves this property, as does taking the
trace to obtain the record probability.  The same induction applies
when later controls are chosen from earlier outcomes.

Consequently, if $\mathcal{I}_{\rm tot}$ denotes the Fisher information
for the summed rate in any such protocol, the two-rate information
matrix is
\begin{equation}
 \mathcal{I}=\mathcal{I}_{\rm tot}
 \begin{pmatrix}1&1\\1&1\end{pmatrix}.
\end{equation}
It has rank at most one.  Additional distances, longer acquisition,
and adaptive decoding cannot remove this degeneracy within the stated
model.  Independent information or a physically justified difference
in operators, correlations, or control response is necessary.  This
is an identifiability limitation, not a claim that the two physical
explanations are ontologically equivalent.

For a reproducible numerical illustration of Eq.~\eqref{eq:local_bound},
set the dimensionless exposure $\gamma_0\tau=10^{-3}$, use perfect
syndrome extraction and a decoder correcting all weight-$t$ errors,
and include no other noise.  Direct evaluation of the binomial tail
gives
\begin{equation}
 \begin{array}{c|c|c}
 d & d^2 & \text{upper bound on }p_{L,\mathrm{loc}}\\\hline
 3 & 9 & 3.576\times10^{-5}\\
 5 & 25 & 2.256\times10^{-6}
 \end{array}
 \label{eq:benchmark_values}
\end{equation}
These are conservative bounds, not decoded logical-error predictions
or hardware forecasts.  They can be reproduced by substituting
$p_Z=(1-e^{-0.002})/2$ in Eq.~\eqref{eq:local_bound} and summing from
$k=(d+1)/2$ to $d^2$.  The identical calculation applies to an
environmental channel with the same total rate.

\subsection{OCT Contribution to Logical Error Rate}

Consider a logical qubit in the $[[d^2,1,d]]$ rotated surface code,
implemented with $d^2-1$ syndrome ancillas ($2d^2-1$ qubits in total).
For a specified circuit and sufficiently weak correctable noise below
threshold, an illustrative weak-noise expression at fixed distance is
\begin{equation}
  p_L^\mathrm{QM}(d) \simeq A_d\,p^{\lceil(d+1)/2\rceil}.
  \label{eq:pLQM}
\end{equation}
Here $p$ is a dimensionless physical-fault probability and $A_d$ is a
circuit- and decoder-dependent coefficient.  This fixed-distance expansion
alone is not an asymptotic threshold proof.  Only if a collapse channel
has an \emph{uncorrectable logical component} can an unsuppressed
phenomenological contribution be added, in a regime where both
probabilities are small, as
\begin{equation}
  p_L(d) \simeq A_d\,p^{\lceil(d+1)/2\rceil}
           + \Gamma_\mathrm{OCT}(N)\,\tau_\mathrm{cycle}.
  \label{eq:pLOCT}
\end{equation}
The scaling with $N$ must be derived for a specified operator and code;
as a parameterisation, write
$\Gamma_\mathrm{OCT}(N)=\kappa N^\alpha$ ($\alpha\geq0$).
The phenomenological rate scale $\kappa$ is not the local-dephasing rate
$\gamma_0$ of Eq.~\eqref{eq:local_collapse}, and $\alpha$ is not
universal.  Here $N$ counts the qubits assumed to participate in the
postulated uncorrectable channel.  Only if both data qubits and syndrome
ancillas contribute according to this ansatz does $N=2d^2-1$.  Under that
additional assumption, substituting $N\approx2d^2$ gives
\begin{equation}
  p_L(d) \approx A_d\,p^{\lceil(d+1)/2\rceil}
                + 2^\alpha\kappa\,d^{2\alpha}\,\tau_\mathrm{cycle}.
  \label{eq:pLd}
\end{equation}
Within this model the first term can decrease with $d$, while the second
can eventually grow if $\alpha>0$ (or if cycle times increase).  Whether
an upturn appears at accessible distances depends on the parameters.
Correlated conventional noise and distance-dependent circuit errors can
also produce an upturn; it is not an exclusive OCT signature.

\subsection{Consistency with the Threshold Theorem}

The fault-tolerance threshold theorem concerns noise satisfying the
strength and correlation assumptions of the applicable theorem, together
with an appropriate fault-tolerant construction.  It does not distinguish
fundamental collapse noise from environmental noise with the same channel.
Local collapse-induced dephasing can therefore be suppressed by QEC;
Eq.~\eqref{eq:local_bound} illustrates this in an ideal syndrome-extraction
setting, not a complete noisy-circuit threshold proof.

Sufficiently strong or nonlocal noise may lie outside a theorem's
assumptions, in which case a logical floor would not contradict its
guarantee.  Correlation alone does not establish this: some correlated
noise models also admit thresholds.  Consequently, neither a universal
collapse-induced floor nor the scaling ansatz in Eq.~\eqref{eq:pLOCT}
follows from objective collapse alone.  The projected operator,
correlations, circuit, and decoder must establish any unsuppressed term.
An observed floor or upturn can also arise from conventional noise or an
inadequate extraction schedule and is not, by itself, evidence against the
threshold theorem or evidence for objective collapse.

\section{Proposed Experiment}

\subsection{Platform: Quantinuum Helios}

The Quantinuum Helios processor uses $^{137}$Ba$^+$ computational ions
in a QCCD (quantum charge-coupled device) architecture with
$^{171}$Yb$^+$ sympathetic coolant ions.  Table~\ref{tab:helios} lists
documented specifications from the June 2026 data sheet and the Helios
technical paper~\cite{HeliosData2026,Helios2025}.  Earlier real-time QEC
work provides architectural background, not Helios-specific
specifications~\cite{RyanAnderson2021}.

\begin{table}[h]
\centering
\caption{Documented Helios specifications~\cite{HeliosData2026,Helios2025}.
  Gate duration and fidelity are representative operation-level values,
  not end-to-end syndrome-cycle guarantees.}
\label{tab:helios}
\begin{tabular}{p{2.6cm}p{4.4cm}}
\toprule
Parameter & Value \\
\midrule
Ion species
  & $^{137}$Ba$^+$ (hyperfine, $\nu\approx8.04\,\mathrm{GHz}$) \\
Coolant species  & $^{171}$Yb$^+$ \\
Physical qubits  & 98 \\
2Q gate fidelity & Representative $99.921\%$ \\
2Q gate duration & Approximately $70\,\mu\mathrm{s}$ (gate only) \\
2Q operation zones & Four \\
Native 2Q gate
  & $\mathrm{ZZPhase}(\theta)=e^{-i\theta\pi ZZ/2}$ \\
Mid-circuit meas. & Native (QCCD zone shuttling) \\
Code cycle times & To be measured for each compiled circuit \\
\bottomrule
\end{tabular}
\end{table}

The proposed experiment would run distance-3 and distance-5 surface-code
memories simultaneously, requiring 66 physical qubits in total.  This fits
within Helios's documented 98-qubit capacity by qubit count; an executable
parallel syndrome schedule remains to be validated.  Adding a simultaneous
$d=7$ memory (97 qubits) would require 163 qubits in total and is a target
for next-generation hardware.

\subsection{Surface Code Layout}

The rotated surface code $[[d^2,1,d]]$ is defined on a $d\times d$
grid of data qubits~\cite{Fowler2012}.  Its implementation adds $d^2-1$
X- and Z-type syndrome ancillas at plaquette centres and boundary edges,
for $2d^2-1$ physical qubits in total.

\medskip
\noindent\textbf{d\,=\,3 (17 qubits).}  Data qubits $D_0$--$D_8$ in a
$3\times3$ grid.  The eight stabiliser generators are:

\medskip
\noindent\textit{X-type} ($\mathrm{AX}_0$--$\mathrm{AX}_3$):
\begin{align}
  S^X_0 &= X_{D_1}X_{D_2}X_{D_4}X_{D_5}, \nonumber\\
  S^X_1 &= X_{D_3}X_{D_4}X_{D_6}X_{D_7}, \nonumber\\
  S^X_2 &= X_{D_0}X_{D_3}\quad\text{(left boundary)}, \nonumber\\
  S^X_3 &= X_{D_5}X_{D_8}\quad\text{(right boundary)}.
\end{align}

\noindent\textit{Z-type} ($\mathrm{AZ}_0$--$\mathrm{AZ}_3$):
\begin{align}
  S^Z_0 &= Z_{D_0}Z_{D_1}Z_{D_3}Z_{D_4}, \nonumber\\
  S^Z_1 &= Z_{D_4}Z_{D_5}Z_{D_7}Z_{D_8}, \nonumber\\
  S^Z_2 &= Z_{D_1}Z_{D_2}\quad\text{(top boundary)}, \nonumber\\
  S^Z_3 &= Z_{D_6}Z_{D_7}\quad\text{(bottom boundary)}.
\end{align}

All 16 pairs $\{S^X_i,S^Z_j\}$ share exactly 0 or 2 data qubits
(verified exhaustively), ensuring commutativity.  Representative checks:
$S^X_0\cap S^Z_0=\{D_1,D_4\}$,\  $S^X_2\cap S^Z_0=\{D_0,D_3\}$,\
$S^X_3\cap S^Z_1=\{D_5,D_8\}$.

Logical operators are $\bar{Z}=Z_{D_0}Z_{D_3}Z_{D_6}$ (left column) and
$\bar{X}=X_{D_0}X_{D_1}X_{D_2}$ (top row), anticommuting on $D_0$.

\medskip
\noindent\textbf{d\,=\,5 (49 qubits).}  Use the following explicit rule
for either odd distance $d=3,5$.  Label data qubits by $(i,j)$, with
zero-based row and column indices, and $D_{di+j}$ at that site.  Each
interior plaquette with upper-left corner $(i,j)$ acts on $(i,j)$,
$(i,j{+}1)$, $(i{+}1,j)$, $(i{+}1,j{+}1)$; it is Z-type for $i{+}j$ even
and X-type otherwise.  Add weight-2 X checks on the left edge at even $i$
and the right edge at odd $i$, each joining rows $i,i{+}1$.  Add weight-2
Z checks on the top edge at odd $j$ and the bottom edge at even $j$, each
joining columns $j,j{+}1$.  All edge indices range from $0$ to $d-2$.
This gives $(d^2-1)/2$ checks of each type, hence 24 syndrome ancillas at
$d=5$, and reproduces the $d=3$ generators above.  Logical Z and X strings
run along the left column and top row, respectively.  These definitions
specify the ideal code; a hook-error-safe noisy extraction schedule still
requires circuit-level validation.

\subsection{Syndrome Extraction Circuit}

With $R_a(\theta)=e^{-i\theta\pi\sigma_a/2}$ and
$\mathrm{ZZPhase}(\theta)=e^{-i\theta\pi ZZ/2}$, a CNOT decomposition is
\begin{multline}
  \mathrm{CNOT}(c,t) = e^{-i\pi/4}
  R_z\!\left(-\tfrac{1}{2},c\right)
  R_x\!\left(-\tfrac{1}{2},t\right)
  R_y\!\left(\tfrac{1}{2},t\right)\\
  \times\;\mathrm{ZZPhase}\!\left(\tfrac{1}{2},c,t\right)
  R_y\!\left(-\tfrac{1}{2},t\right).
  \label{eq:CNOT}
\end{multline}

\noindent\textbf{Z-stabiliser:} We would reset ancilla $\mathrm{AZ}_i$
to $\ket{0}$, apply one $\mathrm{CNOT}(D_k,\mathrm{AZ}_i)$ per neighbour
to accumulate the Z-parity, and measure the ancilla mid-circuit.

\noindent\textbf{X-stabiliser:} We would reset ancilla $\mathrm{AX}_i$ to
$\ket{0}$, apply $H$ to prepare $\ket{+}$, and apply one
$\mathrm{CNOT}(\mathrm{AX}_i,D_k)$ per neighbour to accumulate the
X-parity.  A final $H$ would precede measurement in the Z basis.

Each weight-4 syndrome requires four ZZPhase gates, whereas boundary
weight-2 checks require two.  At the representative gate-only duration,
four sequential entangling operations account for about
$280\,\mu\mathrm{s}$; this is not a syndrome or code-cycle duration.
Single-qubit rotations, cooling, transport, reset, measurement, and
contention for the four two-qubit operation zones must be scheduled
explicitly for both simultaneous codes.  Neither four zones nor a pulse
duration establishes an attainable parallel schedule.  The technical
paper's representative 55-ms depth-1 time for a 98-qubit random-pairing
program is also not a surface-code cycle time~\cite{Helios2025}.
Actual cycle durations must be measured before using
Table~\ref{tab:sensitivity}; we assume no numerical cycle time here.
We would decode syndrome bits each cycle by minimum-weight perfect
matching (MWPM) and track Pauli corrections classically.

\section{Sensitivity Analysis}

\subsection{Fisher Information and Detection Threshold}

Over $M$ shots, each consisting of $T_\mathrm{cyc}$ code cycles
(total memory exposure $T=M T_\mathrm{shot}$, where
$T_\mathrm{shot}=T_\mathrm{cyc}\tau_\mathrm{cycle}$), let $q$ be the
probability of an incorrect final logical readout in one shot.  In a simplified independent
Bernoulli-shot model, assume $q=q_\mathrm{QM}+\Gamma_\mathrm{OCT}
T_\mathrm{shot}$ for small $\Gamma_\mathrm{OCT}T_\mathrm{shot}$, where
$q_\mathrm{QM}$ is a \emph{per-shot} probability.  For independent flips
of the measured logical bit with probability $p_L^\mathrm{QM}$ per cycle,
the exact background probability is
\begin{equation}
  q_\mathrm{QM}
  = \frac{1-\bigl(1-2p_L^\mathrm{QM}\bigr)^{T_\mathrm{cyc}}}{2}
  \simeq T_\mathrm{cyc}\,p_L^\mathrm{QM}.
  \label{eq:qQM}
\end{equation}
The approximation requires $T_\mathrm{cyc}p_L^\mathrm{QM}\ll1$.  This is
an odd-parity probability, not the probability of at least one
intermediate flip; general logical channels require their own mapping to
the final readout.  The Fisher information for detecting
$\Gamma_\mathrm{OCT}$ is then
\begin{equation}
  \mathcal{F}(\Gamma_\mathrm{OCT})
  = \frac{M T_\mathrm{shot}^2}{q(1-q)}
  = \frac{T T_\mathrm{shot}}{q(1-q)}.
\end{equation}
Near the null hypothesis and for $q_\mathrm{QM}\ll1$, the
Cram\'er--Rao bound gives
$\sigma(\Gamma_\mathrm{OCT})\geq
\sqrt{q_\mathrm{QM}/(T T_\mathrm{shot})}$.  The idealised time for
$3\sigma$ sensitivity is therefore
\begin{equation}
  \boxed{
    T_\mathrm{min}\simeq
    \frac{9\,q_\mathrm{QM}}
         {T_\mathrm{shot}\,\Gamma_\mathrm{OCT}^2}.
  }
  \label{eq:Tmin}
\end{equation}
This is an asymptotic local precision estimate for an efficient estimator,
not a specified detection-power calculation.  It assumes a known
background, independent shots, $M q_\mathrm{QM}\gg1$, and a small signal
relative to the background, away from probability boundaries.  A test
with specified false-positive probability and power requires the
binomial likelihood (or its justified Poisson limit), especially near
zero background or the boundary $\Gamma_\mathrm{OCT}=0$.  For example,
with exactly zero known background and no observed failures, the
one-sided 95\% upper limit in this linear per-shot model is
$\Gamma_\mathrm{OCT}\leq(1-0.05^{1/M})/T_\mathrm{shot}
\simeq2.996/T$, not zero as a naive extrapolation of
Eq.~\eqref{eq:Tmin} would suggest.  Fitting an unknown QEC floor or
correlated drift requires additional data and changes the sensitivity.
For a fixed preparation/readout overhead $T_\mathrm{overhead}$ per shot,
the wall-clock acquisition time is
$T_\mathrm{wall}=M(T_\mathrm{shot}+T_\mathrm{overhead})$.  Thus
Eq.~\eqref{eq:Tmin} is an exposure requirement; acquisition takes at least
$(1+T_\mathrm{overhead}/T_\mathrm{shot})T_\mathrm{min}$, before additional
calibration time or downtime.

\noindent\textbf{Practical constraint.}  Each shot must satisfy
$T_\mathrm{cyc}\,p_L^\mathrm{QM/cycle}\ll1$ to keep the logical qubit
alive with high probability.  For $T_\mathrm{cyc}=100$, the shot
durations would be $100\tau_3$ and $100\tau_5$, where $\tau_d$ is the cycle
duration to be measured at distance $d$ under simultaneous operation.
Estimating
$q_\mathrm{QM}$, SPAM
effects, and the achievable integration time requires a calibrated
circuit-level noise model.  Equation~\eqref{eq:Tmin} alone does not
establish a numerical reach or experiment duration.

\begin{table}[h]
\centering
\caption{Required timing inputs for $T_\mathrm{cyc}=100$.
  The $\tau_d$ are unmeasured circuit durations, not device specifications.
  Preparation and final readout add wall-clock overhead.}
\label{tab:sensitivity}
\begin{tabular}{cccc}
\toprule
$d$ & Physical qubits & $\tau_\mathrm{cycle}$ & $T_\mathrm{shot}$ \\
\midrule
3 & 17 & $\tau_3$ & $100\tau_3$ \\
5 & 49 & $\tau_5$ & $100\tau_5$ \\
\bottomrule
\end{tabular}
\end{table}

An upturn requires the difference between the assumed OCT contributions
at $d=5$ and $d=3$ to exceed any decrease in the conventional
logical error rate.  The two cycle times and the conventional QEC
background must be included in this comparison.  No numerical crossover
or acquisition time follows from the values in Table~\ref{tab:sensitivity}.

\noindent\textbf{What the two-distance experiment can and cannot claim.}
With $d=3$ and $d=5$ only, a decrease in the calibrated logical error
rate is compatible with ordinary QEC suppression; it does not exclude
correctable collapse channels.  An increase would require further
investigation of correlated noise, cycle-time differences, and decoding
effects before it could be associated with an OCT model.  Two points do
not establish a U-shape.  A null result can bound $\gamma_0$ only after
specifying the collapse operator, its projected logical rate, and the
background uncertainty.

Determining a scaling exponent requires at least three distances and a
noise model that separates code-dependent conventional errors from the
postulated collapse contribution.  The reach of longer integration or
hybrid hardware cannot be quantified from the present inputs.

\subsection{Noise Calibration and Hardware Validation}

A hardware study must record the backend identifier, compiled gate and
shuttling schedule, measured duration of every cycle, preparation and
readout basis, per-cycle syndrome bits, final logical measurement, shot
timestamps, and run/batch identifiers for both distances.  Prepare both
$\ket{0_L}$ and $\ket{+_L}$ memories, vary the number of cycles and
idle duration, and interleave matched controls to track drift.  Report
per-shot logical failures $k_{d,b,T}$ out of $M_{d,b,T}$ shots for each
distance $d$, basis $b$, and duration $T$, together with uncertainty
intervals; a syndrome-bit frequency alone is not a logical failure
rate.  Compare a decoder calibrated on separate data against a
circuit-level noise simulation including reset, readout, leakage,
correlations, and idle errors.  Test the simulation on held-out batches
before using it as $q_\mathrm{QM}$ in Eq.~\eqref{eq:Tmin}.

For the local-$Z$ benchmark of Eq.~\eqref{eq:local_collapse}, measure
physical dephasing independently (for example with matched Ramsey idle
controls) and propagate its uncertainty through the decoder.  Even
perfect syndrome and logical data determine only $\gamma_\mathrm{tot}$
when the environmental channel has the same operator; no positive
objective-collapse attribution is possible without an independently
justified distinguishing prediction.  A hardware feasibility claim also
requires demonstrating the compiled $d=3$ and $d=5$ circuits, measured
cycle/shot times, sustained throughput, and stable logical failure
rates across independent runs.  Emulator output cannot substitute for
these measurements.

\subsection{Complementary Power-Spectrum Protocol}

Continuous monitoring via a coupled ancilla is a possible future
extension, not a derived sensitivity channel here.  A quantitative
spectrum requires a specified logical observable and ancilla coupling,
the measurement backaction and response function, and an
operator-to-current derivation with units and a stated one- or two-sided
spectral convention~\cite{Clerk2010,WisemanMilburn2010}.
Discrete preparation/readout fidelity is not continuous-measurement
efficiency or measurement strength.  Without those definitions and
independent background calibration, no spectral amplitude, white-noise
collapse floor, or numerical sensitivity is asserted.  Monitoring cannot
lift the identical-generator degeneracy of
Eq.~\eqref{eq:identifiability} under its stated assumptions.

\subsection{Systematic Rejection}

Table~\ref{tab:sys} lists controls needed before interpreting an excess
logical error as a possible collapse contribution.  None is individually
an OCT-specific signature.

\begin{table}[h]
\centering
\caption{Controls for a model-dependent excess-noise search.}
\label{tab:sys}
\begin{tabular}{p{2.0cm}p{4.5cm}}
\toprule
Observable & Required control \\
\midrule
$p_L$ vs.\ $d$
  & Code-specific circuit and correlated-noise model \\
$p_L$ vs.\ $T$
  & Matched-time background and drift calibration \\
Future monitoring
  & Observable, gain, efficiency, backaction, and shot-noise calibration \\
Correlation with env.
  & Monitor known environmental and device noise \\
\bottomrule
\end{tabular}
\end{table}

Agreement with controls is necessary but not sufficient to attribute any
excess to objective collapse.

\section{Discussion}

\subsection{Relation to the Penrose--Di\'osi Programme}

The proposals of Penrose~\cite{Penrose1996,Penrose2004} and
Di\'osi~\cite{Diosi1987,Diosi1989} address the same fundamental
question---\emph{is collapse real?}---but assume gravity as the mediating
agent.  Macroscopic spatial superpositions motivate interferometric
tests, while regularized Di\'osi-type models can also be tested through
non-interferometric heating and radiation~\cite{Donadi2021}.  A numerical
comparison requires specified branch mass distributions, separations,
smearing, exposure, and experimental sensitivity; no universal
sensitivity gap is asserted here.

Our approach is complementary to mass-based proposals and existing
non-interferometric tests~\cite{Vinante2017,Carlesso2016,Nimmrichter2014}
only for collapse operators with an independently identifiable spin-qubit
component.  Its sensitivity depends on how that component projects onto
the encoded logical qubit and survives error correction.
\begin{itemize}
  \item \emph{Penrose--Di\'osi}: tests a specific mechanism at
    laboratory mass scales.
  \item \emph{This work}: proposes a test for additional logical noise in a
    specified spin-sector collapse and background model.
\end{itemize}
Neither a null result nor unexplained excess in this protocol alone
decides whether objective collapse occurs.

A recent superconducting benchmark is directly relevant.  Google Quantum
AI demonstrated monotonic exponential error suppression across $d=3,5,7$
surface codes on the Willow processor, reaching a logical error rate of
$\varepsilon_7\approx1.43\times10^{-3}$ per cycle~\cite{Acharya2025}.
This demonstrates suppression of ordinary logical errors across these
distances.  Without specifying the coupling of a collapse operator to
those qubits and the cycle duration, the result cannot be converted into
an OCT rate bound or compared directly to a rate in $\mathrm{s}^{-1}$.

\subsection{Model Dependence and the Spin-Sector Caveat}

Equation~\eqref{eq:Lindblad} describes Markovian channels under the
stated assumptions.  Their logical effect depends on $L_k$, spatial
correlations, and the QEC circuit.  The experiment is not a test of every
Markovian OCT, and non-Markovian dynamics require a separate likelihood
and measurement protocol.

\noindent\textbf{Actual barium encoding.}  Helios encodes its qubit in the
$^{137}$Ba$^+$ electronic ground-state hyperfine pair~\cite{Helios2025},
labelled in the zero-field basis as
\begin{align}
  \ket{0}_{\rm Ba} &= \ket{6S_{1/2};F=1,m_F=0},\\
  \ket{1}_{\rm Ba} &= \ket{6S_{1/2};F=2,m_F=0}.
\end{align}
Their splitting is approximately $8.04\,\mathrm{GHz}$.  At the device's
finite bias field, these labels denote the corresponding adiabatically
connected, field-dressed eigenstates; projectors below refer to those
actual encoded states.  The $^{171}$Yb$^+$ coolant states are not the
computational basis.  Define the single-ion projectors and Pauli operator
\begin{align}
  P_a &= \ket{a}_{\rm Ba}\!\bra{a}_{\rm Ba},\quad a\in\{0,1\},\\
  P &= P_0+P_1,\quad Q=I-P,\quad Z=P_0-P_1.
\end{align}
For a Hermitian atomic operator $\hat A$, its encoded block is
\begin{equation}
  P\hat AP = a_I P + a_X X + a_Y Y + a_Z Z,\qquad
  a_\nu = \tfrac12\,\mathrm{Tr}\!\left(\sigma_\nu P\hat AP\right),
\end{equation}
where $\sigma_I=P$, $\sigma_X=X$, $\sigma_Y=Y$, and $\sigma_Z=Z$ are the
encoded identity and Pauli operators.  In particular,
$a_Z=(\bra{0}\hat A\ket{0}-\bra{1}\hat A\ket{1})/2$, with all matrix
elements evaluated in the barium states above.  The off-block matrix
elements $Q\hat AP$ must also be specified: the encoded block alone does
not determine leakage or ionisation.

\noindent\textbf{Explicit full-space benchmark.}  For the local-dephasing
example, stipulate the dimensionless operator
\begin{equation}
  \hat A_{\rm bench}=P_0-P_1
  \label{eq:Abench}
\end{equation}
on the full single-ion atomic Hilbert space, with eigenvalue zero on every
orthogonal bound or continuum state.  This is a complete, bounded
Hermitian operator, not merely an unspecified qubit block.  It obeys
$P\hat A_{\rm bench}P=Z$ and $Q\hat A_{\rm bench}P=0$.  Independent
generators $\gamma_0\mathcal{D}[\hat A_{{\rm bench},j}]$ therefore restrict
exactly to Eq.~\eqref{eq:local_collapse}, where
$\mathcal{D}[A](\rho)=A\rho A^\dagger-\{A^\dagger A,\rho\}/2$.  For an ion
initially supported in $P$, this generator gives
\begin{equation}
  \dot\rho_{01}=-2\gamma_0\rho_{01},\qquad
  \left.\frac{\mathrm{d}}{\mathrm{d}t}\mathrm{Tr}(Q\rho)
  \right|_{\rm bench}=0.
\end{equation}
More generally, an initially encoded pure state $\ket{\psi}$ has
instantaneous leakage rate
\begin{equation}
  \left.\frac{\mathrm{d}}{\mathrm{d}t}\mathrm{Tr}(Q\rho)
  \right|_{\gamma\mathcal{D}[\hat A]}
  =\gamma\,\bigl\|Q\hat A\ket{\psi}\bigr\|^2.
\end{equation}
Thus all direct excitation and ionisation matrix elements of
$\hat A_{\rm bench}$ vanish by construction.  For the isolated idle-ion
Hamiltonian whose eigenstates define $P_0$ and $P_1$,
$[\hat A_{\rm bench},H_{\rm at}]=0$, so this dissipator also produces no
change in mean atomic energy.  These statements concern this generator
alone, not laser-driven gates, motional coupling, or other device noise.

The zero extension in Eq.~\eqref{eq:Abench} is an explicit
phenomenological assumption, not a derivation from a universal
spin-coupled collapse mechanism.  It demonstrates a consistent barium
dephasing model without direct atomic excitation; it does not establish
that atomic-stability bounds are negligible for other operators.  A
microscopic proposal must supply its own barium matrix elements, including
continuum couplings, rather than inherit these zeros.  Likewise,
mass-density CSL/GRW or regularized Di\'osi models do not automatically
yield this projector operator or a nonzero $a_Z$; their encoded action
requires a separate calculation with the actual spatial and internal
states.

For a specified collapse operator, a calibrated null result could
constrain its contribution to the encoded spin-qubit sector.  The complete
operator may also have mass-density, spatial, or energy components that
this protocol does not probe.  No operator-independent bound follows.

\subsection{Near-Term Feasibility}

The 66-qubit layout fits within the documented 98-qubit count, but
parallel syndrome schedules, shot rates, and logical error floors need
hardware-specific validation.  The proposed monitoring protocol also
requires a demonstrated coupling and calibrated readout.  A duration or
sensitivity forecast is deferred until these inputs are measured.

\subsection{Outlook: Hardware Roadmap}
\label{sec:outlook}

The two-distance ($d=3$, $d=5$) layout uses 66 physical qubits.
Table~\ref{tab:roadmap} lists potential scale-up targets, conditional
on validated circuits and noise models.

\begin{table}[h]
\centering
\caption{Simultaneous-code resource counts.  $N_{\rm anc}$ denotes the
  total syndrome-ancilla count; the last row of distances includes every
  odd distance from 3 through 11.}
\label{tab:roadmap}
\begin{tabular}{p{1.5cm}p{1.5cm}p{1.5cm}p{2.3cm}}
\toprule
Distances & Total qubits & $N_{\rm anc}$ & Capability \\
\midrule
$d=3,5$
  & 66
  & 32
  & Calibrate two-distance logical noise \\
$d=3,5,7$
  & 163
  & 80
  & Test a model-specific scaling hypothesis \\
$d=3$--$11$
  & 565
  & 280
  & Extend controlled distance scan \\
\bottomrule
\end{tabular}
\end{table}

The respective data-qubit counts are 34, 83, and 285; adding the
ancillas gives the totals shown.  The three-distance layout does not
fit Helios: it requires 163 physical qubits, approximately
2.5 times the two-distance count.  Additional qubits alone do not
guarantee comparable logical error rates across distances; matched
calibration and independent controls remain necessary.

Multi-distance QEC with syndrome decoding could be adapted to other
processors, subject to their native gate sets and measurement schedules.

\section{Conclusion}

We have established an identical-generator identifiability limitation
and an explicit ideal-QEC bound for local spin dephasing.  They show why
additional correctable noise need not produce a logical floor and why
syndrome data alone cannot identify its collapse origin.  A two-distance
surface-code experiment using 66 physical qubits could characterise
logical noise and test independently specified spin-coupled operators.
The corrected per-shot Fisher-information calculation gives an idealised
time formula, but a numerical bound requires measured per-shot backgrounds,
systematic uncertainties, and an operator-to-logical-noise mapping.

Neither a two-point upturn nor an uncalibrated white-noise spectrum is a
unique signature of objective collapse.  A three-distance comparison
($d=3,5,7$; 163 physical qubits), hardware-specific circuit validation,
and independent noise controls are needed to test a model-specific scaling
prediction.  Correctable collapse channels remain indistinguishable from
matching conventional channels and need not produce a floor.  A channel
with no action on the encoded degrees of freedom cannot be constrained by
this protocol.

\begin{acknowledgments}
The author thanks the Quantinuum hardware team for public documentation of
the Helios device.  This work was inspired by the Penrose--Di\'osi
programme for gravitationally induced collapse and by the growing
fault-tolerant capabilities of trapped-ion quantum processors.
Generative AI assistance (GitHub Copilot) was used for manuscript
revisions, mathematical exposition, and consistency checks.  Responsibility
for the scientific content and source verification remains with the author.
\end{acknowledgments}


\section*{Disclaimer}

This paper was prepared for informational purposes by the Global Technology
Applied Research center of JPMorgan Chase \& Co.  This paper is not a
product of the Research Department of JPMorgan Chase \& Co.\ or its
affiliates.  Neither JPMorgan Chase \& Co.\ nor any of its affiliates makes
any explicit or implied representation or warranty and none of them accept
any liability in connection with this paper, including, without limitation,
with respect to the completeness, accuracy, or reliability of the
information contained herein and the potential legal, compliance, tax, or
accounting effects thereof.  This document is not intended as investment
research or investment advice, or as a recommendation, offer, or
solicitation for the purchase or sale of any security, financial instrument,
financial product or service, or to be used in any way for evaluating the
merits of participating in any transaction.

\end{document}